\documentclass[sigconf]{acmart}

\renewcommand\footnotetextcopyrightpermission[1]{} 

\usepackage[normalem]{ulem}
\usepackage{array}
\usepackage{amsmath}

\usepackage{blindtext}
\usepackage{booktabs}
\usepackage{caption}
\usepackage{multirow}
\usepackage{graphicx}
\usepackage{float}
\usepackage{subfig}
\usepackage{enumitem}
\usepackage{pifont}
\usepackage{diagbox}
\usepackage{amsmath}
\usepackage{amsthm}
\usepackage{algorithm}
\usepackage{algorithmic}
\usepackage{xcolor}
\usepackage{booktabs}
\usepackage{tabularx}

\usepackage{xcolor}
\usepackage{tcolorbox}

\tcbuselibrary{breakable}

\tcbset{
    takeawaystyle/.style={
        sharp corners,
        colback = white,
        before skip= 3pt,
        after skip= 3pt,
    },
    promptstyle/.style={
        breakable,
        sharp corners,
        boxrule=0.4pt,
        leftrule=2pt,
        left=4pt,
        right=4pt,
        top=4pt,
        bottom=4pt,
        fontupper=\footnotesize,
        fonttitle=\footnotesize\bfseries,
        coltitle=black,
        before skip=3pt,
        after skip=3pt,
        left=1pt,
        right=1pt,
        top=1pt,
        bottom=1pt
    }
}

\newtcolorbox{boxH}{
    takeawaystyle,
    colback = gray!8, 
    colframe = black!60,
    boxrule = 0.5pt, 
    leftrule = 3pt,
    left=1pt,
    right=1pt,
    top=1pt,
    bottom=1pt
}

\newcommand{\algcomment}[1]{%
  \unskip\hfill
  {\footnotesize\textcolor{green!50!black}{\textit{// #1}}}%
}

\newcommand{\codename}{\texttt{AdapLLM}\xspace}

\usepackage{tikz}

\newcommand{\out}[1] {}

\newcounter{codeLineCntr}

\reversemarginpar
\newif\ifnotes
\notestrue

\newcommand{\punt}[1]{}

\renewcommand{\eqref}[1]{Equation~(\ref{#1})}

\newcommand{\proc}[1]{\ifmmode\mbox{\textsc{#1}}\else\textsc{#1}\fi}

  \newcommand{\func}[1]{\ifmmode\mathrm{#1}\else\textrm{#1}fi} %

\newcounter{remark}[section]

\begin{document}

\title{Adaptive Execution for Out-of-Core LLM Inference}


\author{
Jiawei Luo$^*$\quad
Di Wu$^{\mathsection}$\quad
Simon Dobson$^*$\quad
Blesson Varghese$^*$
}
\affiliation{%
 \institution{
   $^*$University of St Andrews, UK
   \quad
   $^\mathsection$Zhejiang University of Technology, China
 }
 \country{\mbox{}}
}


\begin{abstract}
Out-of-core LLM inference enables a single compute platform to run
an LLM whose weights exceed its available memory by loading weights
from storage during inference. However, repeated weight loading can
stall computation and slow down inference. Existing systems mitigate
this limitation through three strategies: reducing weight I/O,
overlapping weight loading with computation, and loading weights in
parallel. We uncover a previously overlooked source of performance
variation: the choice and configuration of these strategies
(the execution plan) must account for the LLM, device, and changing
runtime conditions; otherwise, inference may see little speedup or
even become slower. We present \codename, which coordinates the
three strategies through a novel layer-wise asynchronous
weight-loading framework, deployment-aware planning, and runtime
execution adaptation. Across 16 LLM--device combinations, \codename
outperforms all evaluated baselines, achieving up to 2.58$\times$
speedup over default \texttt{llama.cpp} while maintaining the
highest speedup throughout all tested runtime changes. 
\end{abstract}

\maketitle

\section{Introduction}
\label{sec:introduction}
\begin{figure}[t]
    \centering
    \includegraphics[width=\columnwidth]
    {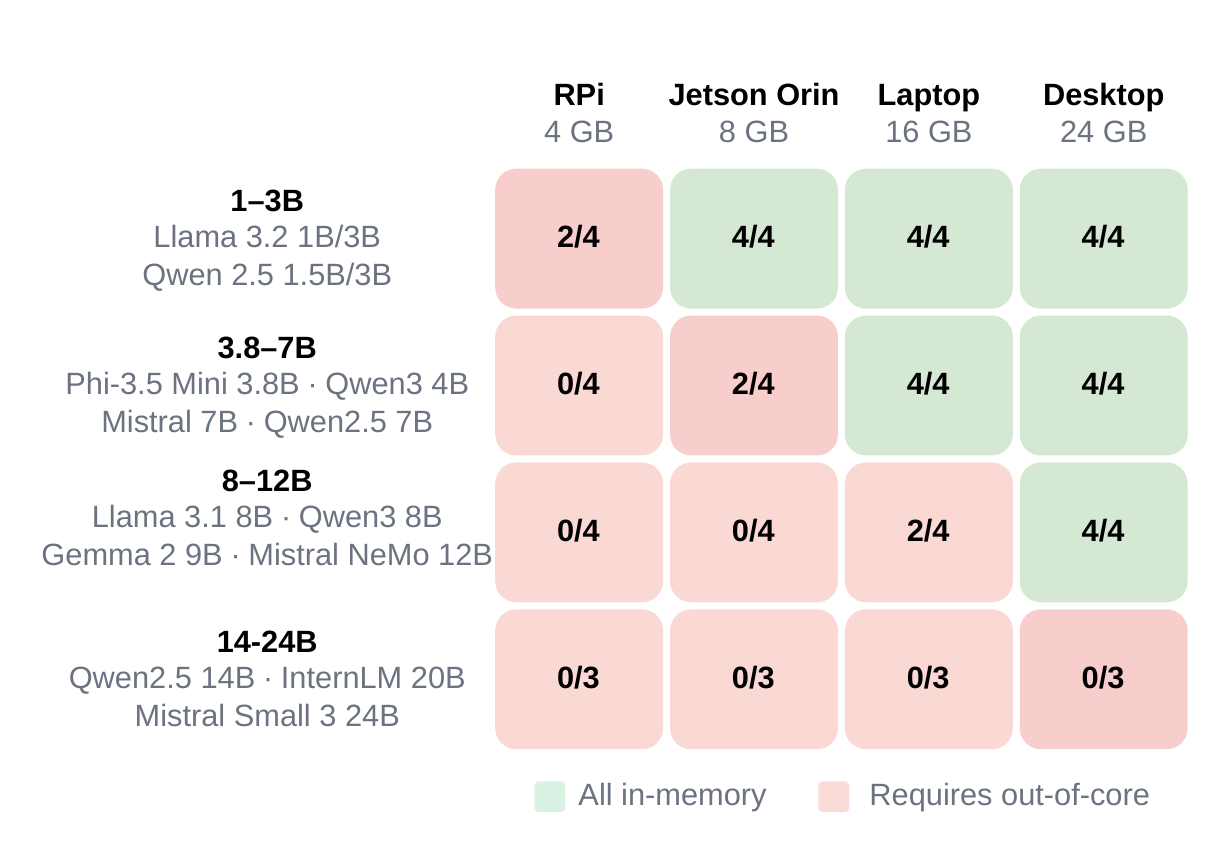}
    \caption{Out-of-core inference requirements for representative LLMs and single compute platforms assuming FP16 model weights. The fraction indicates the number of LLMs whose weights fit entirely in memory over the total number of LLMs in the corresponding model-size group.}
    \label{fig:ooc_requirements}
\end{figure}

The memory available on single compute platforms, such as edge devices, laptops, or desktops, is a critical constraint for deploying large language models (LLMs)~\cite{sheng2023flexgen,song2024powerinfer,alizadeh2024llm,rasley2020deepspeed}. When LLM weights cannot fit entirely within the available memory, \textit{out-of-core LLM inference}\footnote{Out-of-core inference refers to execution when the size of LLM weights is larger than the available memory by storing a part of the weights in secondary storage, and transferring them to the main memory on demand.} becomes necessary. This is commonly required for local LLM deployments because, as illustrated in Figure~\ref{fig:ooc_requirements}, many compute platforms cannot accommodate the entire LLM in main memory~\cite{alizadeh2024llm,xue2024powerinfer}. Moreover, LLM weights share main memory with the KV cache, temporary data, operating system (OS), and other applications~\cite{kwon2023efficient,sheng2023flexgen}. Thus, out-of-core inference is necessary even when the weights fit in main memory.

\begin{figure}[t]
    \centering
    \includegraphics[width=\columnwidth]
    {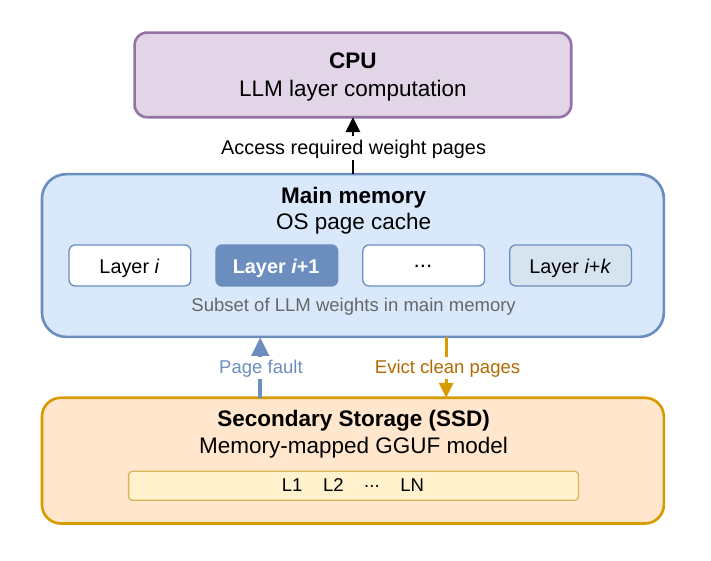}
    \caption{Memory mapping of out-of-core LLM inference in \texttt{llama.cpp}. The required weight pages are loaded on demand from the memory-mapped GGUF file into main memory.}
    \label{fig:llama-cpp-out-of-core}
\end{figure}

Modern LLM inference frameworks support out-of-core LLM inference by retaining only a subset of the LLM weights in main memory and loading the remaining weights from secondary storage on demand. Figure~\ref{fig:llama-cpp-out-of-core} illustrates this in \texttt{llama.cpp}~\cite{llamacpp}, a widely used framework for LLM inference on a single local compute platform. \texttt{llama.cpp} stores the LLM weights in a GGML Universal File (GGUF) format~\cite{gguf} on secondary storage and accesses them via memory mapping. The OS retains recently accessed pages of model weights, which we refer to as weight pages, in the page cache. When a required weight page is unavailable, the resulting page fault will load it from secondary storage, while clean pages are evicted when memory is needed. However, OS-managed demand paging is unaware of when and which weight pages the LLM will access, and therefore cannot coordinate weight loading with LLM computation. Thus, when the size of the LLM weights is larger than the available main memory, computation of LLM layers may repeatedly stall while waiting for missing weight pages. Consequently, \textbf{weight I/O becomes a major performance bottleneck}.

To mitigate the I/O bottleneck, three classes of execution strategies are considered in the literature: (i) reducing the volume of weight I/O, (ii) overlapping weight loading with computation, and (iii) exploiting I/O parallelism. For example, PowerInfer-2~\cite{xue2024powerinfer} reduces weight I/O by exploiting activation sparsity. Since only a subset of neurons are activated for a given input, the weights associated with those neurons are loaded, while the weights of frequently activated neurons are retained in memory. However, as the gap between the LLM size and available memory increases, reducing weight I/O requires higher levels of sparsity, which significantly degrades model accuracy. H2O~\cite{zeng2025h2o} overlaps weight loading with computation to hide I/O latency, but provides limited performance benefit when the time for I/O is substantially higher than for computation. \textit{LLM in a Flash}~\cite{alizadeh2024llm} improves I/O throughput by reusing weights and a storage-aware data layout that converts fragmented memory accesses of weights into larger contiguous reads. However, there is limited benefit when weight accesses are already contiguous and I/O bandwidth remains the bottleneck.

An \textit{execution plan} for out-of-core LLM inference determines \textit{which of the above execution strategies are used} and \textit{how each strategy is configured}, such as the precision of each layer's weights, how many layers to load ahead, and how many
I/O workers used. Existing out-of-core LLM inference systems focus on individual execution strategies in isolation and use static configurations. Our analysis identifies two important characteristics of out-of-core LLM inference. \textit{First, an best-performing plan may combine multiple execution strategies, and both the strategies and their configurations vary across different LLM--device combinations}, as demonstrated in Section~\ref{sec:model_device_variation}. \textit{Second, the configuration of the best-performing plan may change with the runtime conditions even for the same LLM--device combination}, as shown in Section~\ref{sec:runtime_variation}. Changes in available memory and I/O contention during inference may require the execution plan to be reconfigured. These observations raise a fundamental question: 
\textbf{how can out-of-core LLM inference adapt to different
LLM--device combinations and evolving runtime conditions?}

In this paper, we propose \codename, an adaptive execution framework for out-of-core LLM inference. \codename constructs an execution plan tailored to each LLM–device combination and dynamically updates the configurations of the plan as the runtime conditions evolves. Specifically, \codename first characterizes the LLM and device to determine a deployment-specific plan based on their computation, memory, and I/O characteristics. During inference, \codename monitors changes in the runtime conditions and adapts the configurations of the plan to changes in available memory and I/O contention. Oue experiments show taht across 16 LLM--device combinations, \codename outperforms all evaluated baselines, achieving up to 2.58$\times$ speedup over \texttt{llama.cpp} and  maintains the highest speedup throughout all tested changes in available memory and background I/O load.

Our \textbf{research contributions} are as follows:
\begin{itemize}[leftmargin=*]
\item We uncover a previously overlooked source of performance variation in out-of-core LLM inference: a fixed execution plan cannot consistently deliver high speedup across different LLM--device combinations and changing runtime conditions, and can even perform worse than default execution.

\item We propose a novel layer-wise asynchronous weight-loading framework that for the first time accounts for the interactions among weight I/O reduction, computation--I/O overlap, and I/O parallelism through key modules of deployment-aware planning and runtime execution adaptation.

\item We implement \codename, which, to the best of our knowledge, is the first out-of-core LLM inference system to adapt its execution plan to both LLM--device combinations and changing runtime conditions. \codename achieves the highest speedup among the evaluated systems in all tested settings.
\end{itemize}

The rest of this paper is organized as follows. Section~\ref{sec:motivation} motivates adaptive execution for out-of-core LLM inference. Section~\ref{sec:design} presents the design of \codename, and Section~\ref{sec:implementation} describes its implementation. Section~\ref{sec:evaluation} evaluates \codename across LLMs, devices, and runtime conditions. Section~\ref{sec:related_work} discusses related work, and Section~\ref{sec:conclusion} concludes the paper.

\section{Motivation}
\label{sec:motivation}

In this section, we conduct a set of motivating experiments to
examine how the relative performance of different execution plans for
out-of-core LLM inference varies across LLM--device combinations and
with changes to runtime conditions. Following the execution strategies introduced in Section~\ref{sec:introduction}, we consider representative plans that use only one of the three strategies, namely reducing weight I/O, overlapping weight loading with computation, or exploiting I/O parallelism, as well as a plan that combines all three strategies.

\textbf{Experimental Setup.}
We conduct controlled experiments on a Raspberry Pi 5~\cite{raspberrypi5}, an NVIDIA
Jetson Orin~\cite{jetsonagxorindevkit}, an Intel Core Ultra 5 135U laptop~\cite{intel-135u}, and an Intel Core
Ultra 7 265K desktop~\cite{intel-265k}. We evaluate four models, Qwen3 4B~\cite{qwen3technicalreport}, Qwen2.5
7B~\cite{qwen2024qwen25}, Gemma-2 9B~\cite{riviere2024gemma2}, and Qwen2.5 14B~\cite{qwen2024qwen25}, using \texttt{llama.cpp} as the
default inference engine\footnote{\texttt{llama.cpp} is 
selected since it targets LLM inference on local compute platforms and natively supports out-of-core LLM inference. Other widely used frameworks, such as vLLM, 
target GPU serving and do not support out-of-core LLM inference.}. 
We create four representative execution plans.
\textbf{(1) Weight I/O Reduction} reduces the amount of weight data read from storage using model compression. We use low-bit quantization\footnote{Quantization is selected since it is widely adopted for LLM compression. In our tests, it preserves model quality better than other compression techniques, such as pruning, for comparable model sizes.} to form a mixed-precision model. Drawing on recent research~\cite{kwon2026dp}, we assign each layer a precision of 4-bit, 8-bit, or FP16. We limit the quality loss to 0.5\% relative to the full FP16 model. \textbf{(2) Computation--I/O Overlap} overlaps weight loading with computation based on~\cite{zeng2025h2o}.
\textbf{(3) I/O Parallelism} exploits I/O parallelism using multiple I/O workers that concurrently load weights for different future layers. \textbf{(4) Combined} naively combines all three strategies.

We examine how the relative performance of these plans changes across
LLM--device combinations and runtime conditions. We vary either the LLM or
device, keeping the available memory and background I/O load\footnote{Background I/O load is defined as the read bandwidth used by other tasks divided by the SSD's measured maximum read bandwidth} fixed. We then keep the LLM and device fixed while varying either available memory or background I/O load.

\subsection{Impact of LLM--Device Combinations on Performance of Execution Plan}
\label{sec:model_device_variation}

\begin{figure*}[t]
    \centering
    \includegraphics[width=\textwidth]{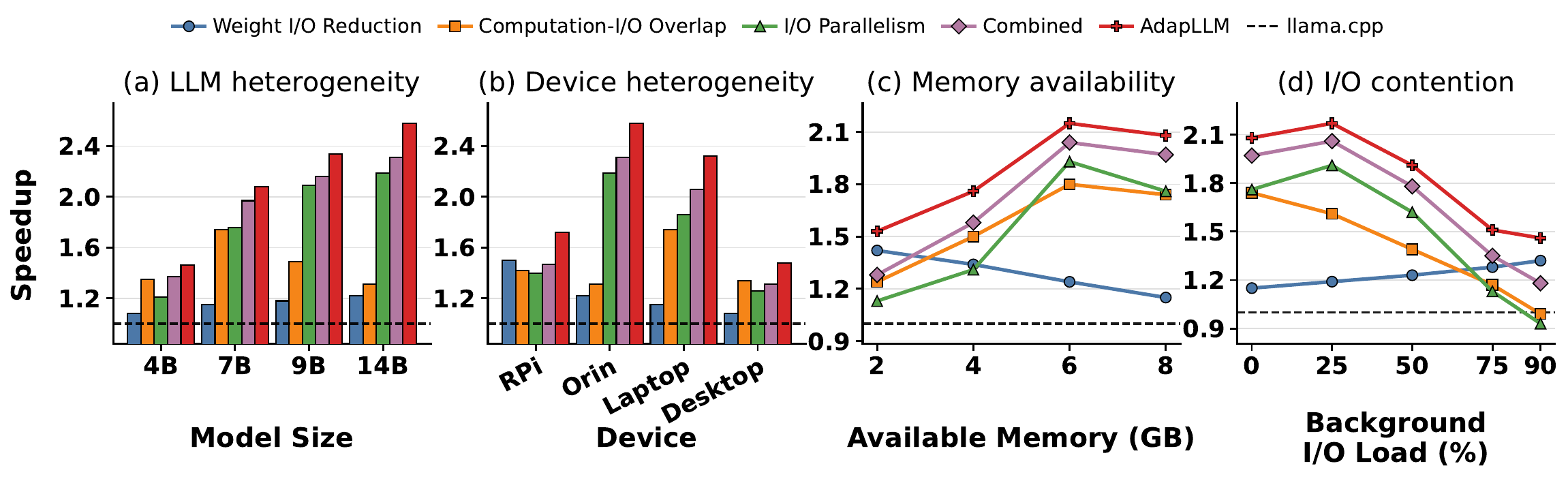}
    \caption{Inference speedup over default \texttt{llama.cpp} for four execution plans and \codename. The dashed line marks the performance of \texttt{llama.cpp}; values below it indicate a slowdown. In (d), background I/O load is the percentage of the SSD's measured maximum read bandwidth used by other tasks. }
    \label{fig:motivation}
\end{figure*}

Figure~\ref{fig:motivation}(a) compares the four plans across four
LLMs on the Jetson Orin, each with an 8~GB memory budget. All
four LLMs require out-of-core execution under this budget. The results show that the four plans outperform \texttt{llama.cpp}
for every model, but no plan comprising a single strategy achieves best performance across all
model sizes. For the 9B and 14B models, \textit{I/O Parallelism} provides higher speedup than \textit{Weight I/O Reduction} and \textit{Computation--I/O Overlap}. This is because 9B and 14B are larger models and more weights are located in storage, concurrent weight loading is more beneficial for inference performance. However, for the 7B model, \textit{Computation--I/O Overlap} and \textit{I/O Parallelism} achieve similar speedups. For the smallest 4B model, \textit{Computation--I/O Overlap} achieves the highest speedup among the plans with a single strategy. This is because, with fewer weights to load, concurrent reads offer limited benefit and may introduce overhead and contention, whereas overlapping weight loading with computation more effectively hides I/O latency.

Figure~\ref{fig:motivation}(b) compares the four plans across devices
using the FP16 Qwen2.5 14B model. Background I/O load is 0\%, so no
background task generates competing traffic between storage and memory. The best performing plan with a single strategy differs across devices: \textit{Weight I/O Reduction} on the Raspberry Pi 5, \textit{I/O Parallelism} on the Jetson Orin and laptop, and \textit{Computation--I/O Overlap} on the desktop. This suggests that differences in compute capability and storage bandwidth affect which single strategy provides maximum benefit, even for the same LLM.

Varying both the LLM and device introduces further variation,
making it less likely that any single strategy would perform best
across all LLM--device combinations. Simply combining all three strategies does not always offer the highest speedups. As shown in
Figure~\ref{fig:motivation}(b), \textit{Weight I/O Reduction}
outperforms \textit{Combined} on the Raspberry Pi 5, while
\textit{Computation--I/O Overlap} outperforms \textit{Combined} on the desktop. This is because combining strategies without accounting for their interactions can offset some of their benefits. Figure~\ref{fig:motivation}(a) and Figure~\ref{fig:motivation}(b) further
show that \codename consistently outperforms \textit{Combined},
indicating room for improvement through coordinated use of the three
strategies, including tuning their configurations jointly.

\begin{boxH}
\textbf{Observation 1:} The benefits of \textit{weight I/O reduction}, \textit{computation--I/O overlap}, and \textit{I/O parallelism} vary across LLMs and devices. No plan with a single execution strategy consistently achieves best performance. Naively combining the three strategies do not achieve the highest speedup. Strategies for each LLM--device combination needs to be coordinated.
\end{boxH}

\subsection{Impact of Runtime Conditions on Performance of Execution Plan}
\label{sec:runtime_variation}

Figure~\ref{fig:motivation}(c) shows the results for Qwen2.5 7B
on the Jetson Orin as available memory increases from 2 to 8~GB,
with background I/O load fixed at 0\%. As available memory increases,
the speedup from \textit{Weight I/O Reduction} declines, while
\textit{Computation--I/O Overlap} and \textit{I/O Parallelism}
generally are effective, although both peak at 6~GB.
Among the plans with a single strategy, \textit{Weight I/O Reduction}
performs best at 2~GB, \textit{Computation--I/O Overlap} at 4~GB,
and \textit{I/O Parallelism} at 6 and 8~GB. The results further demonstrate that even for the same LLM and device, available memory impacts the best plan with a single strategy.

Figure~\ref{fig:motivation}(d) fixes the memory budget at 8~GB
and increases background I/O load from 0\% to 90\%. As background
I/O load rises, competing reads result in a lower storage bandwidth for loading 
weights. The speedup from \textit{Computation--I/O Overlap}
and \textit{I/O Parallelism} consequently decline, while
\textit{Weight I/O Reduction} becomes more effective relative to
the other plans with a single strategy because it reduces the amount of
weight data read from storage. At 75\% and 90\% background I/O loads, \textit{Weight I/O Reduction} achieves the greatest speedup among the plans with a single strategy.

Similarly, \textit{Combined} does not always outperform plans with a 
single strategy. At 2~GB of available memory in
Figure~\ref{fig:motivation}(c), \textit{Weight I/O Reduction}
achieves a higher speedup; the same occurs at 90\% background
I/O load in Figure~\ref{fig:motivation}(d). These results indicate
that combining strategies without adjusting their
configurations may reduce their overall benefit as runtime conditions
change.

\begin{figure*}[htp]
    \centering
    \includegraphics[width=\textwidth]{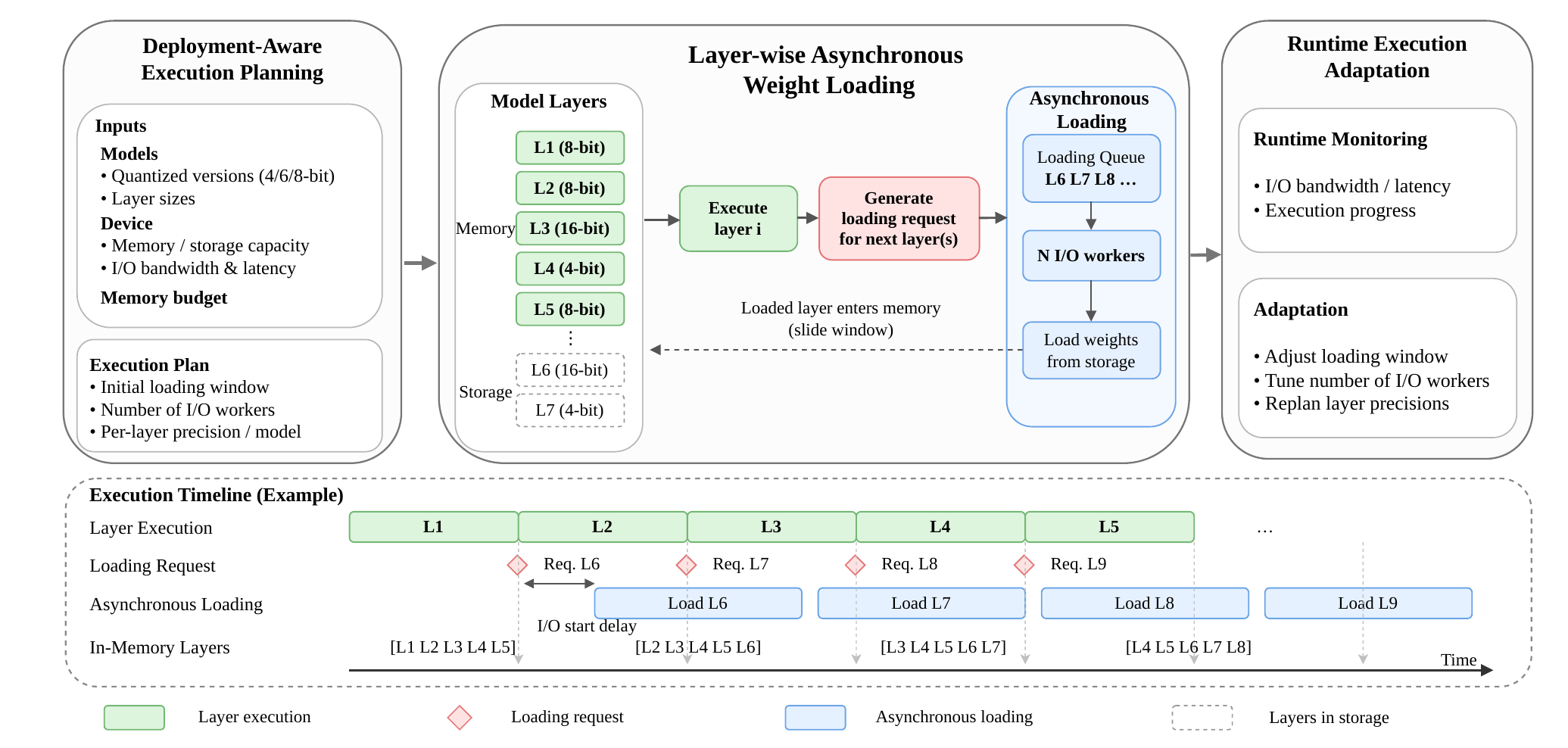}
    \caption{Overview of \codename. \codename first generates a deployment-aware execution plan based on the LLM and device characteristics. During inference, while executing a given layer, upcoming layers are asynchronously loaded, and the execution plan is dynamically adapted based on runtime conditions.}
    \label{fig:adaplan_overview}
\end{figure*}

\begin{boxH}
\textbf{Observation 2:} The best-performing single strategy changes with available memory and background I/O load, even for the same LLM and device. Simply combining all three strategies do not consistently result in the highest speedup. Runtime adjustment of the configurations of the strategies is required.
\end{boxH}

\textbf{Summary.} The above observations show that execution plans for out-of-core LLM inference must account for both the LLM--device combination and changes in available memory and I/O contention. Neither a plan with a single strategy nor a fixed, naive combination of strategies consistently delivers the highest speedup. These findings motivate the three-part design of \codename: Layer-wise
Asynchronous Weight Loading coordinates the execution strategies
(Section~\ref{sec:design:execution}); Deployment-Aware Execution Planning
configures them for each LLM--device combination (Section~\ref{sec:design:offline_planning}); and Runtime Execution Adaptation
adjusts the plan as runtime conditions change (Section~\ref{sec:adaptation}).

\section{\codename}
\label{sec:design}
In this section, we provide the design of \codename and describe how it adapts to different deployment (LLM--device combinations) and runtime conditions. We first present \textit{layer-wise asynchronous weight loading}, the core mechanism of \codename for out-of-core LLM inference (Section~\ref{sec:design:execution}). Building on this mechanism, \textit{deployment-aware execution planning} is developed and incorporated in \codename to determine the configurations of a plan for each LLM--device combination (Section~\ref{sec:design:offline_planning}), and carries out \textit{runtime adaptation} in response to changing memory and I/O conditions (Section~\ref{sec:design:runtime_adaptation}).


\subsection{Layer-wise Asynchronous Weight Loading}
\label{sec:design:execution}

Existing inference engines do not explicitly coordinate layer computation and weight loading. For example, \texttt{llama.cpp} memory maps the GGUF model file and relies on the OS to load the required weights into main memory when they are first accessed for the computation of the layer. However, the OS is unaware of the execution order of the model's layers. Consequently, when a weight page is unavailable in memory, the OS reads it from storage, blocking the corresponding layer computation, which in turn increases inference latency. To address this limitation, \codename introduces the \emph{Layer-wise Asynchronous Weight Loading} mechanism, as illustrated in Figure~\ref{fig:adaplan_overview}. The loading mechanism addresses three key questions: \emph{when} a loading request should be issued, \emph{which} weights should be loaded, and \emph{how} loading should be performed.

Before inference starts, \codename generates an execution plan using
the size of the model's layers and precision options, the device's compute
and storage performance, and the memory available for inference.
The plan determines the initial weight-loading window, which is the number of layers loaded into memory, together with the number of I/O workers and the the lowest precision permitted for each layer (see Section~\ref{sec:design:offline_planning}).

After generating the execution plan, \codename performs out-of-core LLM inference via a layer-triggered compute--loading pipeline, which prefetches layer weights and overlaps their loading with layer computation. Specifically, the completion of a given layer's computation determines \emph{when to load} weights. Once layer \(i\) completes its computation, \codename evicts its weights from main memory, and issues a new loading request. The execution plan determines \emph{which weights to load} by selecting the weights of one or more future layers that can use the memory released by evicting the weights of the former layer and specifying their precision. To determine \emph{how to load}, \codename inserts each request into a global loading queue, from which multiple I/O workers asynchronously load the requested weights while computation proceeds for the current layer. The number of I/O workers is also specified by the execution plan. When the point of execution reaches a given layer, its computation begins if its weights are already in memory, otherwise, execution pauses until the corresponding loading request is completed.

\codename uses layer completion as the condition for loading weights for three reasons. First, the completion of computation of a layer is a clear point at which its weights can be safely evicted and the amount of memory that becomes available is known. This avoids the need to continuously track free memory. Second, the fixed layer execution order of LLMs makes the future weight requests predictable. By requesting a future layer as soon as memory is available, \codename can use the computation time of the remaining layers in memory to maximize the compute--loading overlap. Third, a layer is a pragmatic choice for the granularity of loading. It offers finer control over memory use than loading groups of layers, while avoiding the overhead of loading and coordinating many groups of weights, as required by tensor- or page-level loading.

Finally, during inference, \codename monitors the progress of execution, available memory, and I/O contention. As runtime conditions change, \codename adjusts the execution plan
for upcoming layers (Section~\ref{sec:design:runtime_adaptation}).

\subsection{Deployment-Aware Execution Planning}
\label{sec:design:offline_planning}
\begin{algorithm}[htp]
\caption{Deployment-Aware Execution Planning}
\label{alg:offline_planning}
\begin{algorithmic}[1]

\REQUIRE LLM with $L$ layers; available precision set $\mathcal{B}$;
highest-precision configuration
$\mathbf{b}^{\mathrm H}
=[b_1^{\mathrm H},b_2^{\mathrm H},\ldots,b_L^{\mathrm H}]$;
available weight memory $M$; target device $D$;
maximum worker count $N_{\max}$;
computation-slowdown tolerance $\epsilon$;
maximum accuracy-loss tolerance $\Delta_{\max}$

\ENSURE Execution plan
$\mathcal{P}=(\mathbf{b}^{\mathrm H},W,N)$
and layer-wise precision lower bounds
$\mathbf{b}^{\mathrm{LB}}
=[b_1^{\mathrm{LB}},b_2^{\mathrm{LB}},\ldots,b_L^{\mathrm{LB}}]$

\STATE {\small\color{green!50!black}\bfseries
// Phase 1: Initial Weight-Loading Configuration}

\STATE $W\leftarrow 0$
\STATE $M_{\mathrm{used}}\leftarrow 0$

\FOR{$l=1$ to $L$}
    \STATE $S_l^{\mathrm H}\leftarrow
    \textsc{WeightSize}(l,b_l^{\mathrm H})$

    \IF{$M_{\mathrm{used}}+S_l^{\mathrm H}\leq M$}
        \STATE $M_{\mathrm{used}}\leftarrow
        M_{\mathrm{used}}+S_l^{\mathrm H}$
        \STATE $W\leftarrow W+1$
    \ELSE
        \STATE \textbf{break}
    \ENDIF
\ENDFOR

\algcomment{$W$ is the largest initial window that fits in memory}

\STATE $N\leftarrow 1$

\FOR{$n=1$ to $N_{\max}$}
    \STATE $\delta_n\leftarrow
    \textsc{ProfileComputationSlowdown}(D,n)$

    \IF{$\delta_n\leq\epsilon$}
        \STATE $N\leftarrow n$
    \ENDIF
\ENDFOR

\algcomment{Select the largest worker count within the slowdown limit}

\STATE $\mathcal{P}\leftarrow
(\mathbf{b}^{\mathrm H},W,N)$

\STATE {\small\color{green!50!black}\bfseries
// Phase 2: Layer-Wise Precision Lower-Bound Identification}

\STATE $\mathbf{b}^{\mathrm{LB}}\leftarrow
\mathbf{b}^{\mathrm H}$

\STATE $A^{\mathrm H}\leftarrow
\textsc{EvaluateAccuracy}(\mathbf{b}^{\mathrm H})$

\FOR{$l=1$ to $L$}
    \STATE $s_l\leftarrow
    \textsc{AnalyzeLayerSensitivity}
    (l,\mathbf{b}^{\mathrm H})$
\ENDFOR

\STATE $\boldsymbol{\pi}\leftarrow
\textsc{SortLayersBySensitivity}
(s_1,s_2,\ldots,s_L)$
\algcomment{Rank layers from least to most sensitive}

\FOR{$i=1$ to $L$}
    \STATE $l\leftarrow\pi_i$

    \STATE $\mathbf{b}^{\mathrm{trial}}\leftarrow
    \mathbf{b}^{\mathrm{LB}}$

    \STATE $b_l^{\mathrm{trial}}\leftarrow
    \textsc{NextLowerPrecision}(b_l^{\mathrm{LB}})$

    \STATE $A^{\mathrm{trial}}\leftarrow
    \textsc{EvaluateAccuracy}(\mathbf{b}^{\mathrm{trial}})$

    \STATE $\Delta A\leftarrow
    A^{\mathrm H}-A^{\mathrm{trial}}$

    \IF{$\Delta A>\Delta_{\max}$}
        \STATE \textbf{break}
        \algcomment{Accuracy loss exceeds the tolerance}
    \ENDIF

    \STATE $\mathbf{b}^{\mathrm{LB}}\leftarrow
    \mathbf{b}^{\mathrm{trial}}$
\ENDFOR

\RETURN $\mathcal{P}$ and $\mathbf{b}^{\mathrm{LB}}$

\end{algorithmic}
\end{algorithm}

The goal of \textit{deployment-aware execution planning} is to
configure an initial execution plan for a given LLM--device deployment. Given the characteristics of the LLM and device, together with the memory available for inference, \codename generates detailed configurations for \textit{layer-wise asynchronous weight loading}. The output configurations consists of three parameters, namely the lowest weight precision permitted for each layer, the initial weight-loading window, and the number of I/O workers. Together, these parameters determine which weights are loaded, how many layers are initially in memory, and how many loading requests can be processed concurrently. Algorithm~\ref{alg:offline_planning} summarizes the two-phase planning of \codename. Phase~1 decides how many layers to load ahead and how many I/O workers to use by accounting for the available memory and slowdown due to concurrent I/O. Phase~2 sets the lowest precision allowed for each layer without exceeding the model quality-loss limit. Runtime adaptation can then lower a layer's precision to this limit when needed.

\begin{table*}[ht]
\centering
\caption{Runtime adaptation rules of \codename.}
\label{tab:runtime_adaptation}
\begin{tabularx}{\textwidth}{
    >{\raggedright\arraybackslash}p{0.18\textwidth}
    >{\raggedright\arraybackslash}p{0.16\textwidth}
    >{\raggedright\arraybackslash}X
    >{\raggedright\arraybackslash}X}
\toprule
\textbf{Monitored Signal} &
\textbf{Updated Parameter} &
\textbf{When to Increase $\uparrow$} &
\textbf{When to Decrease $\downarrow$} \\
\midrule

Available memory &
Loading window $W$ &
More layers fit in available memory. &
Current window exceeds memory. \\

Exposed loading stall &
Layer precision $\mathbf{b}$ &
Loading stall remains low. &
Loading stall persists. \\

Average slowdown in layer computation &
I/O workers $N$ &
Slowdown stays below $\epsilon_{\mathrm{low}}$ for $H$ windows. &
Slowdown stays above $\epsilon_{\mathrm{high}}$ for $H$ windows. \\
\bottomrule
\end{tabularx}
\end{table*}

\textbf{Phase 1: Initial Weight-Loading Configuration.}
Before inference starts, \codename determines the number of layers initially read into main memory and the number of I/O workers launched to load weights in parallel. As shown in Algorithm~\ref{alg:offline_planning}, Phase~1 starts with the highest-precision weights and adds layers to the main memory one by one. It stops adding layers when loading a subsequent layer would exceed the available memory. Phase~1 counts how many consecutive layers can fit in the available memory, which defines the initial weight-loading window \(W\). Using the highest-precision weights to identify the weight-loading window ensures that it fits in memory even if runtime adaptation later changes the precision of some layers, since lower-precision weights require less memory. 

\codename then profiles layer computation while gradually increasing the number of concurrent I/O workers. Although additional workers can increase parallelism for loading weights, they may also contend for memory and I/O resources and slow down layer computation due to the CPU resources consumed by the I/O workers. Therefore, \codename increases the number of I/O workers only until an additional worker would slow down layer computation by more than \(\epsilon\). The selected number of I/O workers is denoted as \(N\). In short, Phase~1 decides how many layers to load ahead and how many
I/O workers to use, without using more memory than is available or
slowing down layer computation.

\textbf{Phase 2: Setting the Minimum Precision for Each Layer.}
Phase~1 starts inference with the highest-precision weights. However, changes during runtime to available memory or I/O contention may require \codename to use lower-precision weights. To avoid significantly degrading model quality and incurring the overhead of
checking it at runtime, Phase~2 determines the
lowest precision each layer can use without exceeding the
quality-loss limit before inference. \codename lowers the precision of one layer at a time, leaves the other layers unchanged, measures the resulting drop in model quality, and ranks the layers by the drop in model quality. Starting with the layer that caused the least quality drop, \codename lowers one layer's precision and checks the quality of the whole model. If the total quality loss is not greater than
\(\Delta_{\max}\), it accepts the precision change and considers the next layer. Otherwise, it stops. The resulting \(\mathbf{b}^{\mathrm{LB}}\) specifies the lowest precision allowed for each layer. Together, the two phases decide the number of layers to load ahead, number of I/O workers to use, and the precision to which each layer can be reduced at runtime.

\subsection{Runtime Execution Adaptation}
\label{sec:design:runtime_adaptation}

The execution plan generated before inference may become inefficient when runtime conditions change. For example, other tasks running on the same device may consume memory, compete for storage bandwidth, or interfere with layer computation. \codename therefore monitors available memory, the time to load layer weights, referred to as exposed loading stall, and computation slowdown during inference. These signals are checked at layer boundaries, where \codename generates new loading requests for upcoming layers. \codename uses the measured signals to adjust the parameters of the execution plan for upcoming layers based on the rules in Table~\ref{tab:runtime_adaptation}.

\textbf{Memory-driven window adaptation.}
The loading window \(W\) determines how many upcoming layers can be loaded and retained in memory. When the available memory decreases and cannot accommodate the current window, \codename reduces \(W\) to the
largest number of upcoming layers whose weights fit within the
current memory. It then stops issuing loading requests for
layers outside the updated window. When more memory becomes available, \codename increases \(W\) to load additional layers.

\begin{figure}[t]
    \centering
    \includegraphics[width=\columnwidth]
    {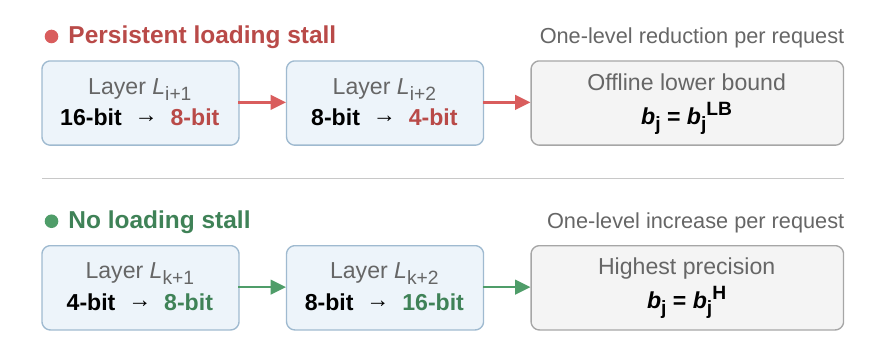}
    \caption{Stall-driven layer precision adaptation. When loading stalls persist, \codename switches upcoming layers to their next available lower-precision versions and continues reducing precision until the loading stalls disappear or the layers reach their minimum permitted precision. When no loading stalls occur, it gradually switches layers to higher-precision versions.}
    \label{fig:precision_adaptation}
\end{figure}

\textbf{Stall-driven layer precision adaptation.} A loading stall indicates that the weights of upcoming layers cannot be loaded before they are required. Repeated loading stalls at subsequent layer boundaries indicate that the current loading demand remains too
high. As shown in Figure~\ref{fig:precision_adaptation}, \codename responds by using the next available lower-precision version
of the upcoming layer's weights, provided its precision remains at or
above the minimum \(b_j^{\mathrm{LB}}\) set during deployment-aware
execution planning.
If loading stalls continue, \codename lowers the precision of
subsequent layers in the same way until loading stalls no longer
occur or all layers reach their minimum permitted precision. Lower precision weights require less storage I/O and memory, allowing them to be loaded more quickly. If no loading stalls occur for a sustained period, \codename switches upcoming layers to their next available higher-precision versions, one layer at a time. This lets \codename use the highest precision that current I/O conditions can support.

\textbf{Interference-driven worker adaptation.}
\codename manages weight loading via a global request queue and a pool of I/O workers. Loading requests are placed in the queue, and the workers consume and process them in parallel. A monitoring window is the interval over which \codename collects
layer computation times and computes their average slowdown. \codename adjusts \(N\) based on the average slowdown in layer computation over each monitoring window. If the slowdown is below \(\epsilon_{\mathrm{low}}\) for \(H\)
consecutive windows, \codename adds one I/O worker, up to the limit
set during planning before inference. If it stays above
\(\epsilon_{\mathrm{high}}\) for \(H\) windows, \codename removes one
worker. Otherwise, \(N\) remains unchanged.

\section{Implementation}
\label{sec:implementation}
We implement \codename on top of \texttt{llama.cpp} commit b7368. During model loading, llama.cpp memory maps the GGUF weight data into the process's virtual address space. Before inference, llama.cpp constructs a computation graph in which operators reference the weight tensors required by each layer. If the model size exceeds the available physical
memory, accessing a
weight page that is not present in main memory triggers a page fault, causing the OS to fetch the page from storage.
However, the original llama.cpp provides no explicit, layer-aware mechanism for asynchronously loading the weights of upcoming layers while the current layer is executing. Moreover, each graph operator is bound to a specific weight representation when the graph is constructed, and llama.cpp does not natively support switching this representation at runtime.

Implementing \codename on top of llama.cpp requires two major extensions. First, \codename must explicitly manage which layer weights are kept in main memory instead of relying solely on the OS's demand-paging mechanism. Weights associated with completed layers must
be evicted to release memory, while those required by upcoming layers must be loaded asynchronously to overlap I/O with computation. Second,
\codename must switch the weight representation used by each operator at runtime, without repeatedly reconstructing the computation graph or
maintaining a separate graph for every possible layer-wise precision configuration. We implement these two mechanisms on top of llama.cpp's existing GGUF-based model representation and computational kernels, which is 
approximately 10.2K lines of C/C++ code.

\textbf{Layer-Wise Weight Eviction and Asynchronous Loading}. 
To overlap weight loading with model execution, we implement an asynchronous I/O runtime using \texttt{io\_uring}, Linux's interface for
submitting and completing I/O operations asynchronously. Loading requests are placed in a shared pending queue and handled by a persistent pool of I/O workers. Upon dequeuing a request, a worker retrieves the precision selected for the target layer and asynchronously loads the corresponding weights from storage. Multiple workers load weights for different upcoming layers in parallel while inference continues with weights already in memory. If loading falls behind layer execution, outstanding requests remain queued until workers become available.

After an \texttt{io\_uring} read completes, \codename manages the loaded weight pages using the Linux memory-management system calls \texttt{mlock}, \texttt{munlock}, and \texttt{madvise}~\cite{linux_mlock,linux_madvise}. Specifically, \texttt{mlock} retains the weight pages in memory until the corresponding layer executes. After execution, \texttt{munlock} removes the memory lock, and \texttt{madvise} with the \texttt{MADV\_DONTNEED} flag informs the kernel that the weight pages are not required and may be reclaimed. Together, these memory-management operations keep prefetched
weights available until use and promptly release their memory afterward.

\textbf{Runtime Precision Switching}. 
Native llama.cpp binds each graph operator to a specific weight representation when the computation graph is constructed. This binding remains fixed after the graph is constructed, preventing the operator from switching to another precision during inference. Moreover, weight representations at different precisions may have different data types and storage locations, making runtime switching non-trivial.

We extend the computation graph construction logic invoked by \texttt{llama\_decode()}, the main llama.cpp function for processing an
inference request. During graph construction, \codename builds a metadata index that maps each layer, tensor name, and precision to the corresponding tensor's data type, shape, storage offset, and size. It also maintains active-weight entries that identify the weight representation currently selected for each layer. The metadata index is shared with the I/O workers, which use it to locate the selected weights when processing loading requests.

At runtime, before a layer executes, \codename invokes \texttt{llama\_pref}\\ \texttt{etch\_runtime\_resolve\_layer()}, a helper function that we add to switch the layer's active weight representation. The function reads the layer's current precision selection, locates the corresponding tensors in the metadata index, and verifies their shapes and data types. It then updates the layer's active weight entries to reference the selected tensors. The layer computation subsequently retrieves its weights through the updated entries. Because switching only requires updating these entries, it incurs limited control overhead and does not require reconstructing the computation graph.

Switching between weight precisions requires no runtime weight conversion. First, \codename performs no online conversion between weight precisions. Each precision-specific representation is quantized offline and stored separately in GGUF format. During runtime, the existing \texttt{llama.cpp} kernels process the selected representation and
perform any block-wise dequantization as part of their normal computation. Second, activations retain the same data type across
layers. Therefore, switching the weight precision of adjacent layers
does not require converting the activations passed between them.

\section{Evaluation}
\label{sec:evaluation}

We evaluate \codename across diverse LLM--device combinations and runtime conditions, and compare it with representative
out-of-core LLM inference baselines. Our evaluation answers three questions. First, how effectively does \codename speedup out-of-core LLM inference across diverse LLM--device combinations (Section~\ref{sec:deployments})? Second, how effectively does \codename adapt its execution plan when available memory and I/O contention change (Section~\ref{sec:adaptation})? Finally, how much do the key system components contribute to the performance improvement, and what overhead is introduced by \codename (Sections~\ref{sec:ablation} and~\ref{sec:overhead})?

Our results provide three main takeaways:
\begin{enumerate}[leftmargin=*]

\item Across 16 LLM--device deployments, \codename outperforms all five baselines, achieving 1.48--2.58$\times$ speedup over \texttt{llama.cpp} (2.00$\times$ on average).

\item As available memory and background I/O load change,
\codename maintains the highest speedup among all evaluated systems, achieving at least 1.22$\times$ speedup even under the most constrained conditions.

\item Ablation results confirm that all three components contribute to the speedup with low overhead: one-time deployment planning takes no more than 21.4~s, and each runtime adaptation update takes less than 11~ms.
\end{enumerate}

\subsection{Experimental Setup}
\label{sec:evaluation_setup}

\noindent\textbf{Testbed.}
We evaluate \codename on four single local compute platforms with diverse compute, memory, and storage capabilities: a Raspberry Pi~5, an NVIDIA Jetson Orin, a laptop with an Intel Core Ultra~5 135U processor, and a desktop with an Intel Core Ultra~7 265K processor. Each platform stores model weights on a locally attached SSD. Table~\ref{tab:hardware} summarizes the hardware configurations.

\begin{table}[htp]
\centering
\caption{Hardware platforms used in our evaluation.}
\label{tab:hardware}
\small
\setlength{\tabcolsep}{3pt}
\renewcommand{\arraystretch}{1.05}

\begin{tabularx}{\columnwidth}{
@{}
>{\hsize=0.95\hsize\raggedright\arraybackslash}X
>{\hsize=1.25\hsize\raggedright\arraybackslash}X
>{\hsize=0.70\hsize\centering\arraybackslash}X
>{\hsize=1.10\hsize\centering\arraybackslash}X
@{}
}
\toprule
\textbf{Platform} &
\textbf{CPU} &
\textbf{Memory} &
\textbf{Storage Interface} \\
\midrule

Raspberry Pi~5 &
4$\times$ Cortex-A76 &
4 GB &
PCIe 2.0$\times$1 \\

Jetson Orin &
12$\times$ Cortex-A78AE &
8 GB &
PCIe 3.0$\times$4 \\

Intel laptop &
Core Ultra~5 135U &
16 GB &
PCIe 4.0$\times$4 \\

Intel desktop &
Core Ultra~7 265K &
24 GB &
PCIe 4.0$\times$4 \\

\bottomrule
\end{tabularx}
\end{table}

\noindent\textbf{Models.}
We evaluate each model using three GGUF weight representations: FP16, Q8, and Q4. FP16 stores model weights in 16-bit floating-point format, whereas Q8 and Q4 use quantization with nominal 8-bit and 4-bit weights, respectively~\cite{llamacpp_quantization}. Specifically, we convert the FP16 model checkpoints to GGUF and quantize them offline using llama.cpp's conversion and quantization tools~\cite{llamacppquantization}. No weight quantization or precision conversion is performed during inference.

\begin{table}[t]
    \centering
    \caption{Evaluated LLMs and their F16 weight sizes.}
    \label{tab:model_size}
    \small
    \setlength{\tabcolsep}{4pt}
    \renewcommand{\arraystretch}{1.08}

    \begin{tabularx}{\columnwidth}{
        @{}
        >{\hsize=0.95\hsize\raggedright\arraybackslash}X
        >{\hsize=0.95\hsize\centering\arraybackslash}X
        >{\hsize=1.10\hsize\centering\arraybackslash}X
        @{}
    }
        \toprule
        \textbf{Model Family} &
        \textbf{Parameters (B)} &
        \textbf{F16 Size (GB)} \\
        \midrule
        Llama~\cite{grattafiori2024llama3}
            & 3 / 8
            & 6.43 / 16.07 \\

        Qwen~\cite{qwen2024qwen25}
            & 4 / 7 / 14
            & 8.05 / 15.23 / 29.57 \\

        Gemma~\cite{riviere2024gemma2}
            & 9 / 27
            & 18.48 / 54.45 \\

        Mistral~\cite{mistral2024nemo,mistral2025small3}
            & 12 / 24
            & 24.51 / 47.10 \\

        InternLM~\cite{cai2024internlm2}
            & 20
            & 39.73 \\
        \bottomrule
    \end{tabularx}
\end{table}

\textbf{Memory and I/O Controls.}
We use Linux control groups (\texttt{cgroups}) to limit the memory available to the LLM inference~\cite{linux_cgroup_v2}. On the same device, all LLMs run with the same memory limit, which
is set to enable out-of-core LLM inference. Across devices, we set the memory limit below the model's weight size and within each device's available memory.
To test changes in available memory, we use Linux \texttt{cgroups} to adjust the memory limit during inference.

We use \texttt{fio}~\cite{fio}, a tool for generating storage I/O load, which runs a background reading task while the LLM inference executes. The task reads a file from the same SSD that is used for out-of-core LLM inference. The background task's reads therefore compete with the LLM inference weight reads for SSD bandwidth.

We measure how fast the SSD can read when no other task is using it. We then set the background task to read at 0\%, 25\%, 40\%, 70\%, 75\%, or 90\% of that measured rate, which we refer to as the background I/O load. For each setting, we measure the background task's actual read rate during inference to check how closely it reaches the intended rate. We run the background task on different CPU cores so that the comparison reflects competition for the SSD bandwidth rather than competition for CPU time.

\textbf{\codename Configuration.}
For each model, \codename first find the minimum precision per layer by testing how reducing the precision of individual layers affects model quality. These tests are carried out before inference using the C4 dataset~\cite{raffel2020exploring}. We measure the LLM quality using perplexity on the C4 dataset and require the degradation of model quality (i.e, increase of perplexity) over the FP16 precision model to no more than 0.5\%, follow the detailed steps described in Section~\ref{sec:design:offline_planning}. For \textit{DP-LLM}, we also use the same model quality control.

For each model, \codename determines the minimum permitted precision for each layer before inference. It tests how lowering one layer's precision affects model perplexity on a subset of the C4 dataset~\cite{raffel2020exploring}, following the procedure in Section~\ref{sec:design:offline_planning}.
The selected precisions must keep the increase of model perplexity~\footnote{Higher perplexity indicates lower model quality.} within 0.5\% of the FP16 model's perplexity.

\codename then profiles each LLM on the target device. It measures the time needed to compute layers and load their weights, and uses these measurements to choose the initial weight-loading window and the number of I/O workers for that LLM--device combination.

\textbf{Baselines.}
We compare \codename with five state-of-the-art out-of-core LLM inference systems that use different strategies to reduce inference latency:

1) \textit{llama.cpp}~\cite{llamacpp} is our default baseline. It memory-maps model weights stored on the SSD and relies on the OS to load and evict weight pages. Because the OS is unaware of when each layer needs its weights, a missing weight page is typically loaded only when inference accesses it, forcing layer computation to wait for the read to finish.

2) \textit{H2O}~\cite{zeng2025h2o} starts loading the weights of upcoming layers while the current layer is still being computed. This allows the loading time to overlap with computation. It uses a weight-loading window to determine how many upcoming layers can have their weights in memory at once, and loads these
weights by a single I/O worker.

3) \textit{LLM in a Flash}~\cite{alizadeh2024llm} uses windowing to keep recently activated weights in memory, so they can be reused in later inference instead of being read from storage again. It also uses row--column bundling, which stores the weights needed for the same
neuron together so they can be loaded in one larger, contiguous read rather than several small reads.

4) \textit{ActiveFlow}~\cite{jia2025scaling} predicts which neurons will be active for the current input. It skips the weights of inactive neurons and prefetches the weights of active neurons while earlier layers are being computed. This reduces weight I/O and overlaps the weight loading with computation.

5) \textit{DP-LLM}~\cite{kwon2026dp} changes the weight precision of individual layers during inference. It assigns different precisions across layers and decoding steps, reducing the amount of weight data that must be loaded by using lower precision. For a fair comparison, we limit the perplexity increase to 0.5\% relative to the FP16 model for both \textit{DP-LLM} and \codename.

All baselines and \codename are evaluated on the same hardware, using the same model, memory limit, background I/O load, input prompts and output lengths.

\textbf{Metrics and Measurements.}
Our primary metric is inference speedup over default \texttt{llama.cpp}, calculated from inference latency. For each setting, we run inference 110 times, discard the first 10 runs as warm-up, and report the mean
of the remaining 100 runs.

\begin{figure*}[!t]
    \centering
    \includegraphics[width=\textwidth]{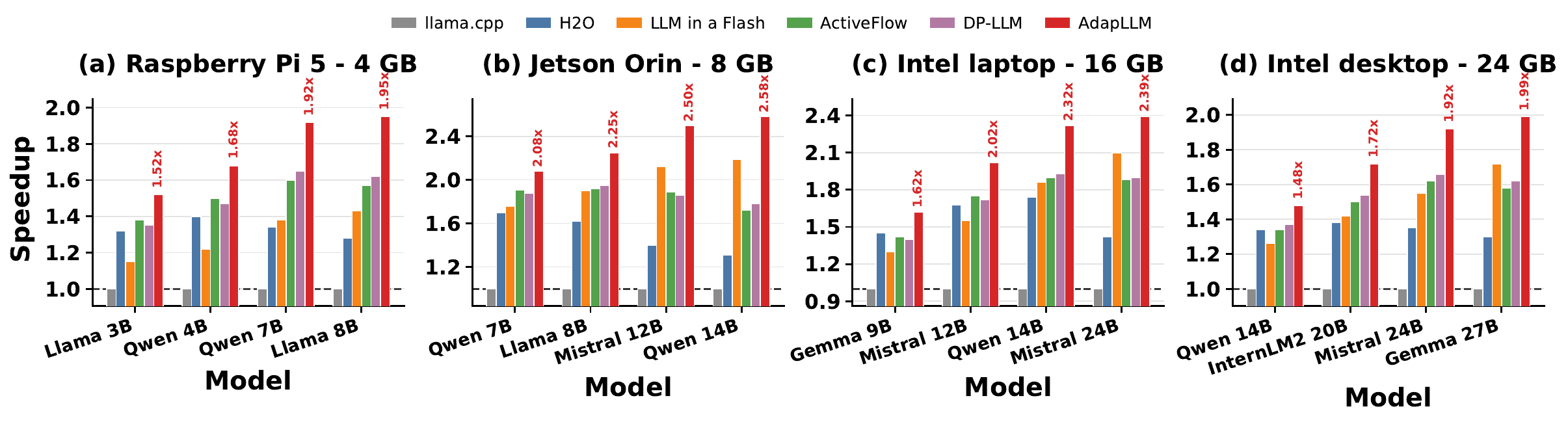}
    \caption{Inference performance of \codename compared to llama.cpp,
    H2O, LLM in a Flash, ActiveFlow, and DP-LLM across different
    LLM--device deployments. Speedup (higher is better) is normalized relative to llama.cpp. Each
    platform evaluates four out-of-core models under the same memory
    budget.}
    \label{fig:overall}
\end{figure*}
 
\subsection{Inference Performance across Models and Devices}
\label{sec:deployments}

Figure~\ref{fig:overall} compares \codename with five baselines on four platforms. We evaluate four LLMs on each platform, giving 16 LLM--device combinations in total. The relative performances of five baselines changes across models and devices. On the Jetson Orin, \textit{ActiveFlow} performs best among the baselines for Qwen 7B, whereas \textit{LLM in a Flash} performs best for Mistral 12B and Qwen 14B. The differences are
even clearer on the Intel laptop, where a different baseline performs best for each LLM: \textit{H2O} for Gemma 9B, \textit{ActiveFlow} for Mistral 12B, \textit{DP-LLM} for Qwen 14B, and \textit{LLM in a Flash} for Mistral 24B.
These results show that the execution plan for out-of-core LLM inference needs to be configured for each LLM--device combination. The baselines reduce weight I/O, overlap weight loading with computation, exploit I/O parallelism, or combine these strategies. Yet no baseline performs best across all deployments in the figure. This variation is consistent with the motivating experiments shown in Section~\ref{sec:motivation}.

However, \codename outperforms all five baselines in every one of the 16 LLM--device combinations. It achieves 1.48--2.58$\times$ speedup over default \texttt{llama.cpp}, with an average speedup of
2.00$\times$. \codename achieves its highest speedup of 2.58$\times$ for Qwen 14B on the Jetson Orin, followed by 2.50$\times$ for Mistral 12B on the same platform.
\codename combines weight I/O reduction, computation--I/O overlap, and I/O parallelism into a coordinated framework. For each LLM--device combination, it generates
an execution plan that sets the layer precision, weight-loading window, and number of I/O workers. Its consistently higher speedup demonstrates the benefit of configuring these three strategies together for each deployment.

\begin{figure*}[t]
    \centering
    \includegraphics[width=\textwidth]
    {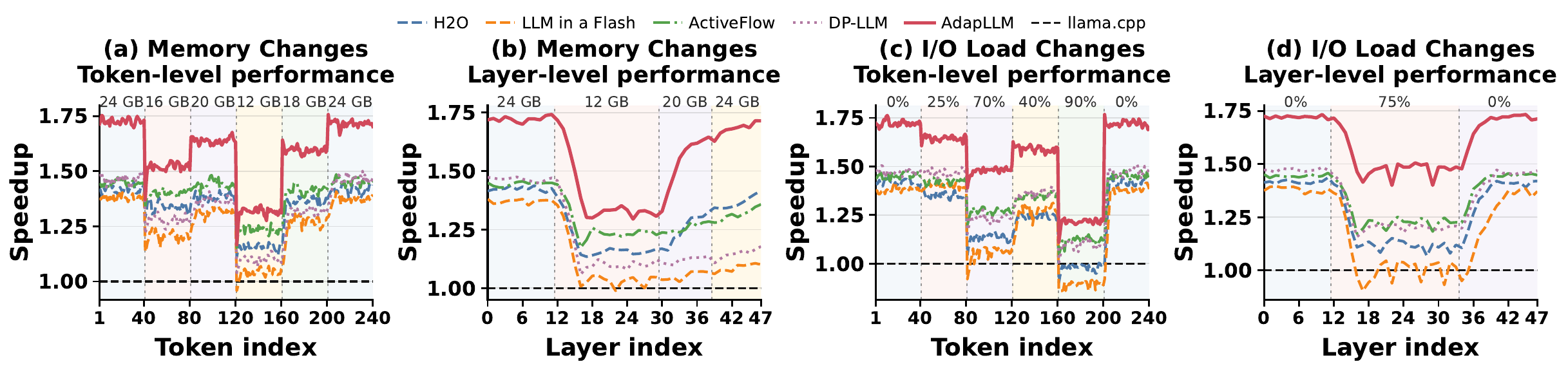}
    \caption{Runtime inference performance of \codename compared to
    H2O, LLM in a Flash, ActiveFlow, DP-LLM, and llama.cpp under
    changing memory availability and I/O contention for 
    InternLM2-20B inference on the Intel desktop.
    (a) Token-level performance as the available memory changes across
    decoding steps. (b) Layer-level performance when the available
    memory changes in a decoding step. (c) Token-level performance
    as the background I/O load changes across decoding steps.
    (d) Layer-level performance when the I/O load changes in a
    decoding step. Speedup (higher is better) is normalized relative to llama.cpp.}
    \Description{Runtime inference speedup of AdapLLM and five
    baselines under changes in available memory and background I/O
    load, shown at both token and layer granularity.}
    \label{fig:runtime_baselines}
\end{figure*}

\subsection{Runtime Performance under Changing Resource Conditions}
\label{sec:adaptation}

We next evaluate how \codename performs when the runtime conditions change during out-of-core LLM inference. We run InternLM2-20B on the Intel desktop and compare \codename against \textit{H2O}, \textit{LLM in a Flash}, \textit{ActiveFlow}, \textit{DP-LLM}, and default \texttt{llama.cpp}. We change either available memory or background I/O load during inference. We test changes between successive token-generation steps (\textit{token-level}) and between layers computation within a single token-generation step (\textit{layer-level}).

\textbf{Changes in Available Memory.}
Figures~\ref{fig:runtime_baselines}(a) and \ref{fig:runtime_baselines}(b) show how inference performance changes of the five baselines and \codename as available memory changes. In Figure~\ref{fig:runtime_baselines}(a), available memory changes every 40 generated tokens, from 24 to 16, 20, 12, 18, and finally 24~GB. The results show that the baselines generally slow down when memory is reduced and speed up when more memory becomes available, although the size of these changes varies. For example, \textit{H2O}'s speedup falls from about 1.4$\times$ to 1.3$\times$ when memory drops from 24 to 16~GB, then rises again when memory increases to 20~GB. At limited memory such as 12~GB, \textit{LLM in a
Flash} achieve similar performance as the default \texttt{llama.cpp}.

Figure~\ref{fig:runtime_baselines}(b) further shows how the five baselines and \codename perform when available memory changes between layers during the generation of a single token. As the model computes the layers for one token, available memory drops from 24 to 12~GB, then rises to 20 and finally 24~GB. All baselines lose speedup when memory drops to 12~GB. Their speedups rise as more memory becomes available in later layers. For example, \textit{H2O}'s speedup falls from about
1.45$\times$ to 1.15$\times$ when memory drops to 12~GB,
then rises to about 1.40$\times$ as memory increases to 20 and 24~GB. 

In contrast, \codename still maintains the highest speedup throughout the generation of tokens and within the generation of a token. 
In both Figures~\ref{fig:runtime_baselines}(a) and
\ref{fig:runtime_baselines}(b), \codename's speedup falls when available memory decreases from 24~GB, but it remains higher than that of all five baselines. As memory returns to 24~GB, its speedup rises and approaches its initial level.
This is because \codename adapts its execution plan to changes in available memory by adjusting the weight-loading window and layer precisions for upcoming layers.

\textbf{Changes in Background I/O Load.}
Figures~\ref{fig:runtime_baselines}(c) and
\ref{fig:runtime_baselines}(d) show performance as background I/O load changes between generated tokens and between layers within a single token, respectively. In (c), the load changes every 40 tokens from 0\% to 25\%, 70\%, 40\%, 90\%, and finally 0\%. The baselines generally lose speedup as background I/O load increases and gain speedup when it decreases. At 90\% load,
\textit{LLM in a Flash} even falls below the default
\texttt{llama.cpp} performance.

In Figure~\ref{fig:runtime_baselines}(d), background I/O load rises from 0\% to 75\% and then returns to 0\% during the computation of a single token. The baselines slow down when the load increases. Their speedups
rise again after the background I/O load increases.

\codename also maintains the highest speedup in both experiments. Although its speedup decreases under heavier I/O contention, \codename remains ahead of all five baselines. It achieves around 1.23$\times$ speedup at 90\% background I/O load in Figure~\ref{fig:runtime_baselines}(c) and 1.40$\times$
at 75\% load in Figure~\ref{fig:runtime_baselines}(d).
These results show that \codename adapts to changing I/O conditions by adjusting the precision of upcoming layers and the number of I/O workers.

Taken together, the experiments on different LLM-device combinations and changes in runtime conditions show that \codename can consistently speedup out-of-core LLM inference across different models and devices while
responding to changes in memory and background I/O load during inference.

\subsection{Impact of System Components}
\label{sec:ablation}
We next examine how \codename's three components—\textit{Layer-wise Asynchronous Weight Loading}, \textit{Deployment-Aware Execution Planning}, and \textit{Runtime Execution Adaptation}—contribute to 
out-of-core inference speedup. We evaluate \textit{Layer-wise Asynchronous Weight Loading} and \textit{Deployment-Aware Execution Planning} while keeping available memory and background I/O load unchanged. We then assess \textit{Runtime Execution Adaptation} while changing these conditions during inference.

\begin{figure}[t]
     \centering
     \includegraphics[width=\linewidth]
     {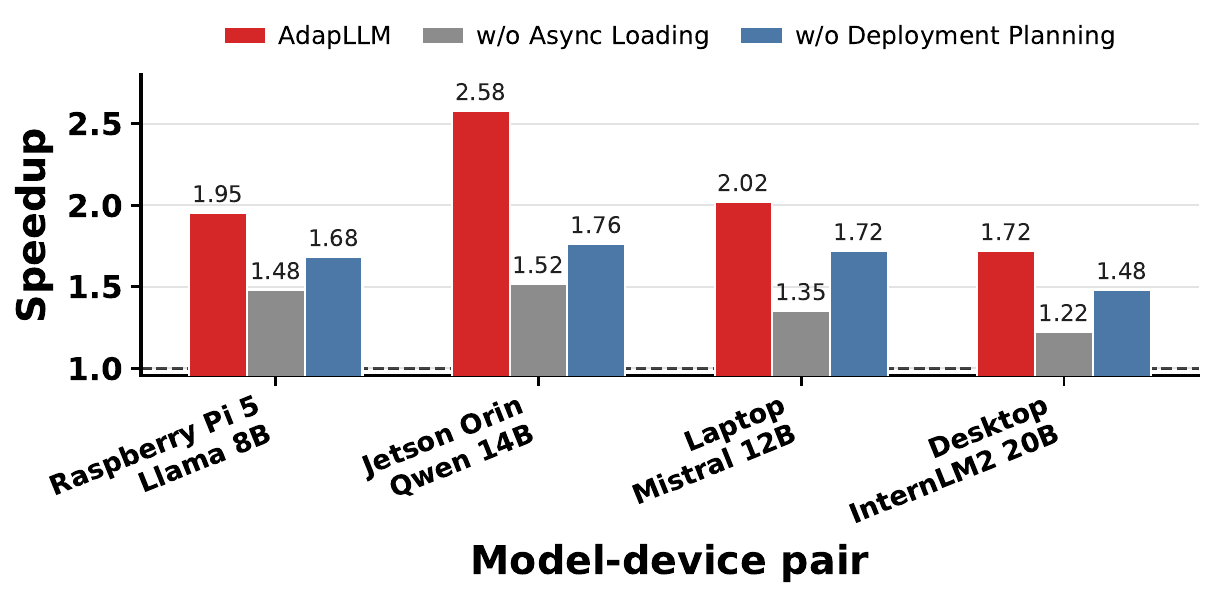}
     \caption{Impact of asynchronous weight loading and deployment-aware
     execution planning across four representative LLM--device pairs.
     Speedup (higher is better) is normalized relative to llama.cpp.}
     \label{fig:deployment_ablation}
\end{figure}

\textbf{Impact of Layer-wise Asynchronous Weight Loading.}
Figure~\ref{fig:deployment_ablation} compares full \codename with a variant without asynchronous weight loading. Across the four LLM--device combinations, asynchronous loading raises the average speedup over default \texttt{llama.cpp} from 1.39$\times$ to 2.07$\times$, making inference 49\% faster than the variant without it. The largest gain occurs for Qwen 14B on the Jetson Orin: speedup rises from 1.52$\times$ to 2.58$\times$, a 70\% improvement.

\textbf{Impact of Deployment-Aware Execution Planning.}
Adding deployment-aware planning raises the average speedup over default \texttt{llama.cpp} from 1.66$\times$ to 2.07$\times$ across the four LLM--device combinations. This makes inference about 25\% faster than the variant without planning. For Qwen 14B on the Jetson Orin, speedup rises from 1.76$\times$ to 2.58$\times$; for InternLM2 20B on the desktop, it rises from 1.48$\times$ to 1.72$\times$. Planning measures layer computation time and weight-loading times on each LLM--device combination, then uses them to set the initial weight-loading window and I/O worker count for that deployment.

\textbf{Impact of Runtime Execution Adaptation.}
We next evaluate the contribution of runtime adaptation using InternLM2-20B on the Intel desktop. We compare \codename with a version without runtime adaptation.We also compare against an offline Oracle. Before inference, we provide the Oracle with every memory and background I/O load used in the experiment and run \codename's deployment-aware planning for each condition. When conditions change, the Oracle immediately uses the corresponding weight-loading window, layer precisions, and I/O worker count. In contrast, \codename detects changes during inference and adjusts these settings through its runtime adaptation module.

\begin{figure*}[t]
    \centering
    \includegraphics[width=\textwidth]
    {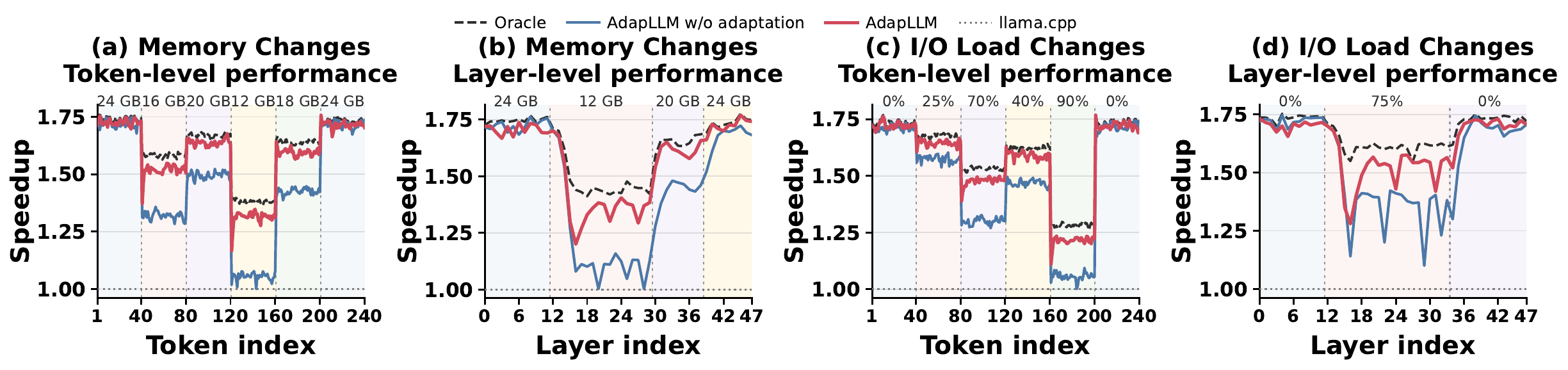}
    \caption{Impact of runtime adaptation under changes in available
    memory and I/O contention for inference using InternLM2-20B on the
    Intel desktop. We compare \codename, \codename without runtime
    adaptation, and an offline Oracle. (a) Token-level performance
    under memory changes. (b) Layer-level performance under memory
    changes. (c) Token-level performance under I/O-load changes.
    (d) Layer-level performance under I/O-load changes. Speedup (higher is better) is
    normalized relative to llama.cpp.}
    \label{fig:runtime_ablation}
\end{figure*}

Figure~\ref{fig:runtime_ablation}(a) and Figure~\ref{fig:runtime_ablation}(c) show the effect of runtime adaptation at token level. During the 12~GB memory phase in Figure~\ref{fig:runtime_ablation}(a), \codename achieves 1.32$\times$ speedup, compared with 1.06$\times$ without adaptation and 1.38$\times$ for the Oracle. During the 90\% background I/O load phase in Figure~\ref{fig:runtime_ablation}(c), the corresponding speedups are 1.22$\times$, 1.06$\times$, and 1.28$\times$. In these two phases, \codename's speedup is within 4.7\% of the Oracle's speedup. Figure~\ref{fig:runtime_ablation}(b) and Figure~\ref{fig:runtime_ablation}(d) show a similar pattern at the layer level: \codename remains close to the Oracle as memory and background I/O load change within the generation of a token.

\begin{figure}[t]
    \centering
    \includegraphics[width=\linewidth]
    {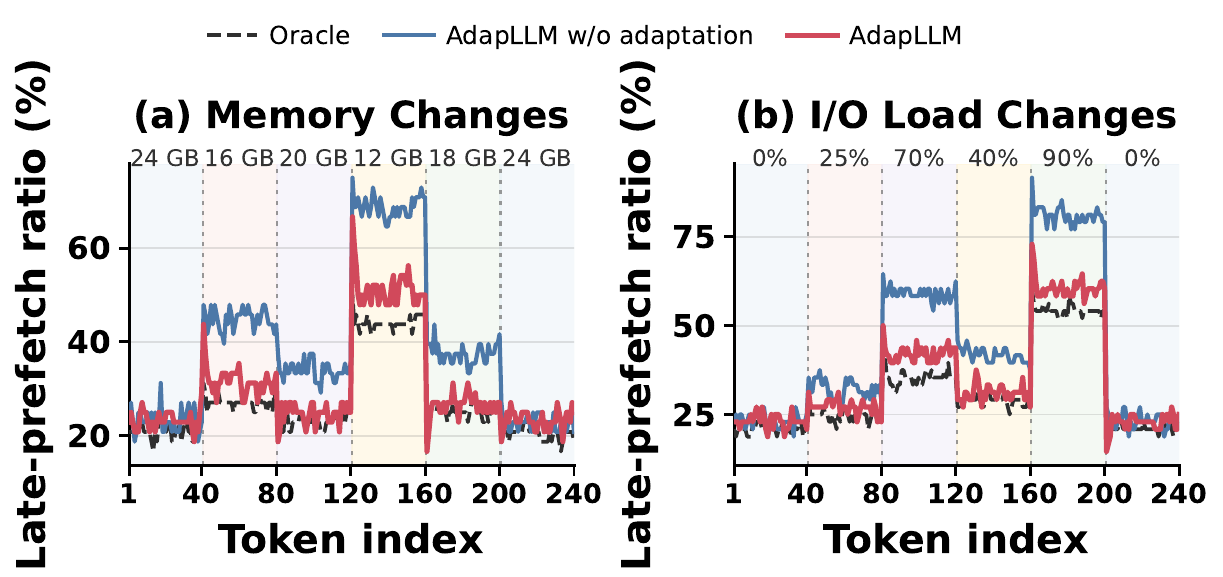}
    \caption{Late-prefetch ratio (lower is better) corresponding to the token-level
    runtime experiments in Figure~\ref{fig:runtime_ablation}.
    (a) Changes in available memory. (b) Changes in I/O contention.}
    \label{fig:runtime_late_prefetch}
\end{figure}

Figure~\ref{fig:runtime_late_prefetch} measures how often layer weights are still being loaded when their layers are ready to compute. We define the late-prefetch ratio as
\[
R_{\mathrm{late}}
=
\frac{N_{\mathrm{late}}}{N_{\mathrm{prefetch}}}
\times 100\%,
\]
where \(N_{\mathrm{late}}\) is the number of layers whose weights are not ready in time, and \(N_{\mathrm{prefetch}}\) is the number
of layers for which weight loading was started ahead of execution. At 12~GB of available memory, the ratio falls from 68.75\% without adaptation to 50.0\% with \codename. At 90\% background I/O load, it falls from 81.25\% to 60.4\%, compared with 54.2\% for the Oracle. These results show that runtime adaptation gets more weights ready before their layers need them, reducing weight-loading stalls and speeding up inference.

\begin{figure}[t]
    \centering
    \includegraphics[width=\linewidth]
    {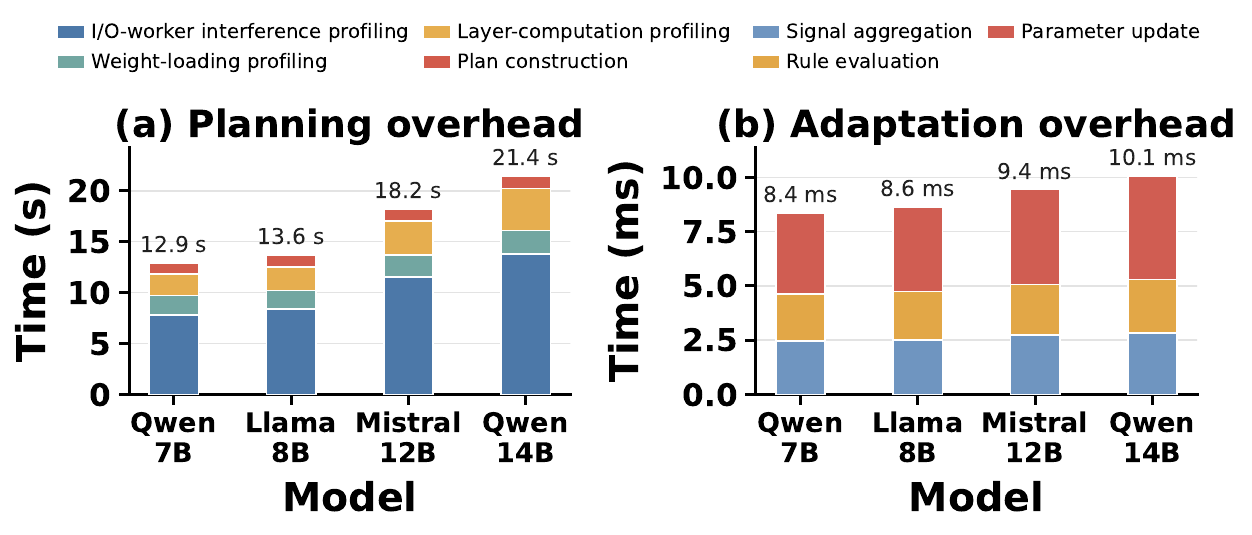}

    \caption{System overhead of \codename on Jetson Orin across four
    models. (a) One-time deployment planning overhead, including
    layer-computation profiling, weight-loading profiling,
    I/O-worker interference profiling, and plan construction.
    (b) Per-update runtime adaptation overhead, including signal
    aggregation, rule evaluation, and parameter update.}

    \label{fig:overhead}
\end{figure}

Overall, asynchronous weight loading overlaps I/O with computation; deployment-aware planning sets the weight-loading window, I/O worker count, and minimum layer precisions for each deployment; and runtime adaptation adjusts these settings as memory and I/O conditions change. Together, the three components make complementary contributions to \codename's inference speedup.




\subsection{System Overhead}
\label{sec:overhead}

Finally, we measure \codename's overhead on the Jetson Orin using Qwen~7B, Llama~8B, Mistral~12B, and Qwen~14B.
Figure~\ref{fig:overhead} reports the one-time cost of creating the execution plan of \codename and the cost of each runtime adaptation.

\textbf{Deployment Planning Overhead.}
Figure~\ref{fig:overhead}(a) reports the time required to construct the initial execution plan for each LLM--device combination. This includes profiling layer computation time, weight-loading time, and
the slowdown in layer computation as the number of I/O workers increases, followed by constructing the plan from these measurements. The total planning time ranges from 12.9~s for Qwen~7B to 21.4~s for Qwen~14B, with Llama~8B and Mistral~12B requiring 13.6~s and 18.2~s, respectively. Planning takes longer for larger models
because these measurements must be collected for more layers. The majority of the planing time is spent collecting measurements rather than constructing
the plan. The plan is created once for each LLM--device combination.

\textbf{Runtime Adaptation Overhead.}
Figure~\ref{fig:overhead}(b) shows the overhead of updating \codename's execution plan when runtime conditions change. Each update summarizes the monitored signals' available memory, weight-loading stalls, and layer-computation slowdown checks the adaptation rules, and adjusts the plan settings. Each update takes 8.4~ms for Qwen~7B and 10.1~ms for Qwen~14B, remaining below 11~ms across all four models. This is a small fraction of the time required to generate a token in our experiments.

\textbf{Summary.}
Across 16 LLM--device combinations, \codename outperforms all five baselines, achieving a 1.48--2.58$\times$ speedup over default \texttt{llama.cpp}, with an average of 2.00$\times$. It also maintains the highest speedup as available memory and background I/O load change. The ablation results show that asynchronous weight loading, deployment-aware planning, and runtime adaptation each contribute to these gains. \codename's deployment planning takes 12.9--21.4~s once per LLM--device combination, while each runtime adaptation update takes less than 11~ms.
\section{Related Work}
\label{sec:related_work}

\textbf{Out-of-Core LLM Inference.}
\label{sec:rw_out_of_core}
Out-of-core LLM inference is required when the size of LLM weights is larger than the available main memory. This requires weights to be loaded from secondary storage to main memory. In \texttt{llama.cpp}, missing weight pages are loaded from secondary storage on demand using OS paging. Unlike GPU-to-CPU weight transfers, loading weights from secondary storage has a higher communication latency. When a layer requires
weight pages that are not available in main memory, computation stalls until the OS loads them. This substantially increases LLM inference latency.

Existing approaches address computation stalls due to weight loading by reducing the volume of I/O, overlapping loading with computation to mask latency, or increasing the effective I/O bandwidth. Activation sparsity reduces weight I/O because weights associated with inactive neurons need not be loaded. PowerInfer-2~\cite{xue2024powerinfer} and ActiveFlow~\cite{jia2025scaling} exploit this property and cache frequently used weights, reducing the volume of weights read from storage. H2O~\cite{zeng2025h2o} and FlexGen~\cite{sheng2023flexgen} overlap weight transfers with computation via prefetching and pipelined execution. LLM in a Flash~\cite{alizadeh2024llm} improves effective I/O bandwidth by organizing weight accesses into larger, more contiguous reads. However, no existing method consistently delivers strong out-of-core
inference performance across different LLMs, devices, and runtime
conditions. Their single-strategy and fixed execution plan cannot adapt different deployment and runtime conditions. This motivates execution plans that account for deployment characteristics that will vary at runtime and adapt to those changes with limited overheads.

\textbf{Weight Quantization.}
Weight quantization represents LLM weights using fewer bits, i.e., at low precision, to 
reduce the model's memory footprint~
\cite{frantar2023gptq,lin2024awq,dettmers2024spqr}.
In out-of-core inference, low precision weights loaded from secondary storage will reduce the size of the weights, but also degrade model quality. The same LLM is therefore often
available in several representations with different
size--quality trade-offs. For example, Qwen2.5-7B-Instruct is
available in FP16 as well as 8-bit and 4-bit quantized versions~\cite{qwen25gguf}: lower precision reduces the weight
size and thus storage I/O, but may also reduce model quality. Inference engines such as \texttt{llama.cpp} also support
multiple precision representations, allowing users to choose a precision
based on memory budget and quality requirements~
\cite{llamacppquantization}.

Mixed-precision quantization uses lower precision for layers that
lose little model quality when quantized and higher precision for more
sensitive layers. This reduces model size while limiting the loss
in quality~\cite{amq,slimllm}. These precisions are commonly selected
offline. In out-of-core inference, however, the choice of precision also depends on whether weight loading stalls computation under the current memory and I/O conditions.  \codename first determines the lowest precision each layer can use without exceeding the model quality-loss limit. During inference, it adjusts layer precision, how many layers are loaded,
and the number of I/O workers.

\textbf{Adaptive LLM Inference Systems.}
LLM inference performance depends on the model, device, and
workload. Since these may be different across deployments, Inference
systems therefore should account for both deployment characteristics and changing runtime  conditions. Prior work searches over hardware and parallelism configurations to meet throughput and latency targets~\cite{cho2026deployment}. HexGen~\cite{jiang2024hexgen} plans computation placement across heterogeneous GPUs, while
DistServe~\cite{zhong2024distserve} allocates resources and parallelism separately for prefill and decoding. LaTune~\cite{zhong2026latune} selects
inference configurations based on available resources.

Other LLM systems adapt execution as runtime conditions change. Sarathi-Serve~\cite{agrawal2024sarathi} schedules prefill and decoding to balance serving throughput and latency, while Llumnix~\cite{sun2024llumnix} reschedules requests across model instances at runtime.  However, these systems do not consider the need to adapt out-of-core LLM inference to different deployments and changing runtime conditions. \codename
addresses this gap by jointly selecting layer precision, the loading
window, and the number of I/O workers for each LLM--device combination,
then adjusting them as available memory and I/O conditions change at runtime.
\vspace{-2mm}
\section{Conclusion}
\label{sec:conclusion}

Out-of-core LLM inference is slowed by repeatedly loading weights
from storage, and the benefits of different weight-loading strategies
depend on both the deployment and the resources available at runtime.
We presented \codename, which coordinates weight I/O reduction,
computation--I/O overlap, and I/O parallelism through layer-wise
asynchronous weight loading. It configures an initial execution plan
for each LLM--device pair and adjusts the loading window, layer
precision, and number of I/O workers as memory and I/O conditions change.
Across 16 deployments, \codename achieves an average 2.00$\times$
speedup over default \texttt{llama.cpp} and up to 2.58$\times$ speedup.
Runtime adaptation improves performance by up to 24.5\% over a
static plan under changing resource conditions. These results show
that configuring weight loading for each deployment and adapting it
during inference can substantially reduce the cost of out-of-core
LLM inference.



\bibliographystyle{ACM-Reference-Format}
\bibliography{main}


\end{document}
\endinput